\documentclass[9pt]{ieeeconf}
 
\usepackage{bm} 
\usepackage{siunitx}
\robustify\bfseries
\usepackage{booktabs}
\usepackage[capitalize,nameinlink]{cleveref}
\crefname{equation}{}{}
\Crefname{equation}{Equation}{Equations}
\usepackage{subcaption}
 
\newcommand{\Z}{\mathbb{Z}}
\newcommand{\E}{\mathbb{E}}
\newcommand{\ba}{\mathbf{a}}
\newcommand{\bb}{\bm{\beta}}
\newcommand{\be}{\mathbf{e}}

\newcommand{\bh}{\mathbf{h}}
\newcommand{\br}{\mathbf{r}}
\newcommand{\bu}{\mathbf{u}}
\newcommand{\bv}{\mathbf{v}}
\newcommand{\bw}{\mathbf{w}}

\newcommand{\by}{\mathbf{y}}

\newcommand{\bE}{\mathbf{E}}
\newcommand{\bI}{\mathbf{I}}

\newcommand{\bS}{\mathbf{S}}
\newcommand{\bR}{\mathbf{R}}

\newcommand{\bq}{\mathbf{q}}
\newcommand{\bG}{\mathbf{G}}
\newcommand{\bzero}{\mathbf{0}}
\newcommand{\bdelta}{\bm{\delta}}
\newcommand{\bomega}{\bm{\omega}}

\newcommand{\tr}{\operatorname{tr}}
\newcommand{\diag}{\operatorname{diag}}

\title{Massive-Scale Covariance Estimation for Array Processing}
 
\addauthor{Luc\'ia Torres}{1}
\addauthor{Nakul Singh}{1}
\addauthor{Mark Davenport}{1}
\addauthor{Justin Romberg}{1}
 
\addaffiliation{1}{Georgia Institute of Technology, Electrical and Computer Engineering}
 
\begin{document}
\maketitle
\begin{abstract}
We develop a framework for estimating the covariance matrix for massive-scale sensor arrays. Under the standard assumption that the sources are uncorrelated, we exploit the fact that every entry of the covariance matrix is a sample of an underlying covariance kernel at a location that depends only on the lags between array elements. This kernel lies in a known linear subspace that, for most array geometries, can be estimated from the $O(M)$ lags generated by $P = O(\sqrt{M})$ array elements. Our proposed method does not rely on uniform spacing or repeated lags, so it applies to arbitrary array geometries (nonuniform, conformal, planar, etc.), and its estimate is positive semidefinite by construction. We extend this approach to broadband scenarios through a space--time kernel. 

The computational complexity does not scale with the complexity of the scene, and its near-linear growth in $M$ makes arrays with tens or even hundreds of thousands of elements computationally feasible. The kernel is estimated using the Fourier extension resulting in a non-negative least-squares problem that can be solved at scale using fast proximal-gradient methods (FISTA) along with nonuniform FFTs.  We also show how our representation of the covariance matrix allows efficient computation of adaptive beamforming weights through matrix-free optimization.
\end{abstract}
 
\section{Introduction}
\label{sec:intro}
Massive arrays with thousands of elements are increasingly common in radar, wireless communications, and many other RF applications. Many of their core processing tasks, such as adaptive beamforming, direction-of-arrival estimation, and detection, depend on the spatial covariance matrix of the received signals. 

The standard estimate, the sample covariance matrix (SCM), requires forming an $M \times M$ matrix, which takes $O(M^2N)$ operations and $O(M^2)$ memory from $M$ elements and $N$ snapshots. This scales poorly and becomes impractical for massive arrays. Beyond computation, the SCM requires sampling every channel, and with thousands of elements, the receivers, data rate, and storage this demands become costly.

Existing alternatives address parts of this problem. Structured estimators exploit the covariance structure, such as Toeplitz averaging, which pools all pairs that share a lag to improve adaptive beamforming~\cite{burg1982,fuhrmann1991}. Sparse-array designs, such as minimum redundancy, nested, and coprime arrays, recover the covariance of large virtual arrays with few physical elements through their lag-space~\cite{moffet1968,pal2010,vaidyanathan2011}. Both approaches, however, require lags on a uniform lattice and neither guarantees, in general, a positive semidefinite (PSD) estimate. Shrinkage estimators and diagonal loading make the SCM well-conditioned but require the formed $M \times M$ matrix and use no structure of the scene~\cite{ledoit2004,chen2010,carlson1988}. Gridless methods use the atomic norm, covariance fitting, or the Wasserstein distance to return PSD estimates with high resolution~\cite{tang2013,yang2016,wang2019}. However, they solve semidefinite programs over $M \times M$ matrices, which cost $O(M^3)$ operations per iteration and are typically formulated for linear arrays on a lattice. None of these methods achieves a PSD estimate by construction, applicability to arbitrary geometries, and scalability to massive arrays all at once.

We present a covariance estimation framework for massive arrays that achieves all three properties while avoiding high computational costs. For a scene containing uncorrelated sources, the covariance between two array elements depends only on the difference in their spatial positions.  As such, the covariance matrix is defined by samples of a covariance kernel $\rho(\bdelta)$ at different lags $\bdelta$.  We show how this kernel can be very accurately represented using sinusoids on a fixed, overdetermined grid of frequencies with non-negative weights. We fit the weights via least squares from the sample covariance of the array, and can even fit them from a subset of only $P = O(\sqrt{M})$ elements. This \emph{Fourier extension} (FE) fit uses only the element positions, a nonuniform FFT (NUFFT), an FFT, and FISTA for the solve, so the full covariance is defined by the weights and is never explicitly formed. As a result, our method requires $O(MN + \sqrt N M\log M)$ operations and $O(M)$ memory per data set.

This work makes three contributions, yielding a method that can be more accurate and efficient than the SCM. First, our covariance estimator applies to arrays of arbitrary geometry. Second, the fit is matrix-free, with a cost that grows nearly linearly in the number of elements. Third, post-processing applications, such as minimum variance distortionless response (MVDR), are computed directly from the fitted weights, again without forming any $M \times M$ matrix. We demonstrate these on several simulated large-scale and broadband examples (Secs.~\ref{sec:exp}--\ref{sec:bb}).
 
\section{Signal Model and Problem}
\label{sec:model}
Consider $M$ elements at positions $\br_m$, $m=1,\dots,M$, receiving $K$ far-field, uncorrelated narrowband sources $s_k(t)$ with direction vectors $\bu_k$ in white noise. The snapshot received at time $t$ is
\begin{equation}\label{eq:snapshot}
    \by(t) = \sum_{k=1}^{K} \ba(\bu_k)\,s_k(t) + \bm{n}(t), \quad  [\ba(\bu)]_m = e^{jk_0\bu^T\br_m},
\end{equation}
where $\ba(\bu)$ is the steering vector with wavenumber $k_0 = 2\pi / \lambda$.

Every entry of the covariance matrix then depends only on the lag between the two elements,
\begin{equation}\label{eq:Rlm}
    R_{\ell m} = \E\!\left[y_\ell(t)\,y_m(t)^*\right] = \rho(\bdelta),\quad 
    \bdelta = \br_\ell - \br_m,
\end{equation}
where the covariance kernel is
\begin{equation}\label{eq:kernel}
    \rho(\bdelta) = \sum_{k=1}^{K} p_k\, e^{jk_0\bu_k^T\bdelta},
\end{equation}
and the $p_k=\E[s_k(t)s_k(t)^*]$ are the signal powers.
The sum of complex exponentials represents the sources using spatial frequencies $\|k_0\bu_k\| \le k_0$, so it is bandlimited, while the white noise appears only at $\bdelta = \bzero$ (i.e., $\ell = m$).

The kernel structure has three consequences that our framework exploits. One, since the kernel is bandlimited and only needed over a finite aperture, it has a predictable number of degrees of freedom (DoF), which grows linearly in $M$, and can be represented by an FE~\cite{boyd2002,adcock2014} whose number of coefficients is a small multiple of the DoF. Two, the entire covariance is determined by the kernel, a single function of the lag. Observing $P$ elements yields $O(P^2)$ samples of this function and can thus give the covariance between any two locations in the aperture, including those never observed. Three, the kernel is a sum of exponentials with non-negative weights, giving it a non-negative spatial spectrum. By Bochner's theorem~\cite{bochner1959,rasmussen2006}, any kernel of this form gives a PSD covariance matrix for any array geometry, so enforcing non-negative weights guarantees a PSD estimate, which is a physical necessity. 

Therefore, we represent the kernel in~\eqref{eq:kernel} with an FE whose $n$ coefficients exceed the DoF by a factor of about $\eta\Omega/k_0$ per dimension, where $\eta > 1$ is the extension factor and $\Omega$ is the half-bandwidth. We expand it over a fixed frequency grid spaced $\pi/T$ apart and limited by $\Omega > k_0$, both calibrated from the element positions and wavelength for each dimension of the array,
\begin{equation}
\label{eq:grid}
    \bomega_k = \frac{\pi}{T}\,\bq_k, \quad
    T = \eta D, \quad
    \big|\bomega_k\big| \le \Omega, \quad     
    \bq_k \in \Z^d,
\end{equation}
for $k = 1,\dots,n$, where $D$ is the aperture. Following the FE, we treat the kernel as periodic on the larger interval, $[-T,T]$, avoiding the artificial discontinuity at the edges of the aperture. The half-bandwidth is chosen so that the grid covers the visible region and extends beyond it. We then model the kernel as
\begin{equation}\label{eq:fe_kernel}
    \rho_{\bb}(\bdelta) = \sum_{k=1}^{n} \beta_k\, e^{j\bomega_k^T\bdelta}, \quad 
    \bb \ge \bzero,
\end{equation}
where $\beta_k$ is the power at grid frequency $\bomega_k$. This has the same form as~\eqref{eq:kernel}, with $k_0\bu_k$ and $p_k$ replaced by $\bomega_k$ and $\beta_k$, respectively. Evaluating~\eqref{eq:fe_kernel} at the lags, $\bdelta$, gives the model covariance matrix
 \begin{equation}
\label{eq:fe_R}
    \bR(\bb) = \bE\,\diag(\bb)\,\bE^H = \sum_{k=1}^{n} \beta_k\, \be_k\be_k^H, \quad [\bE]_{mk} = e^{j\bomega_k^T\br_m},
\end{equation}
where $\be_k$ is the $k$th column of $\bE$ so that $\be_k\be_k^H$ is a rank-one PSD matrix. With $\bb \geq \bzero$, $\bR(\bb)$ is PSD for any array geometry, consistent with Bochner's theorem.

Note that the grid also accounts for noise. The weights in the visible region describe the sources and those outside it, which correspond to no propagating plane wave, absorb the white noise. Thus, $\bb$ recovers the source and noise contributions together, estimating the true kernel through a single set of weights. This kernel estimate only has to hold at the lags of the array, not at every $\bdelta$, which is why the spike at $\bdelta = \bzero$ does not prevent the fit.  
 
\begin{figure}[t]
\centering
\begin{subfigure}{0.49\columnwidth}
    \centering
    \includegraphics[width=\linewidth]{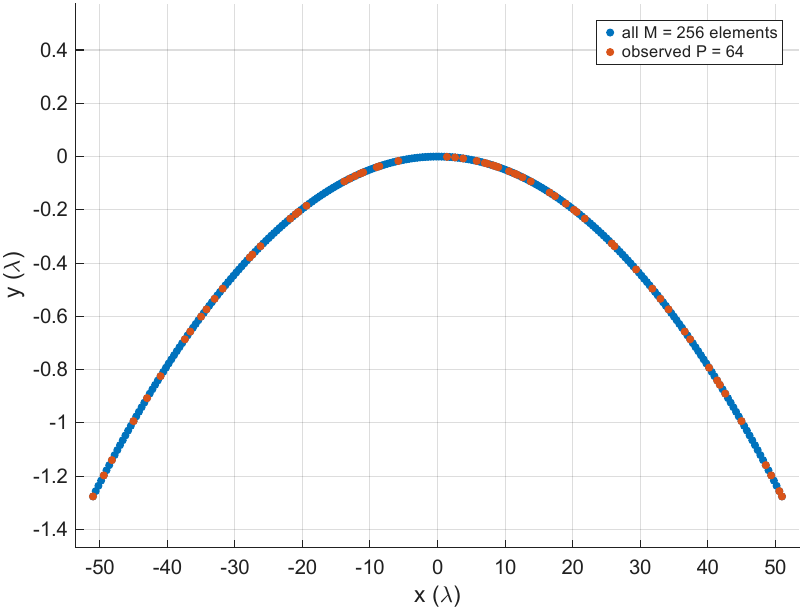}
    \caption{\small\sl Array geometry}
    \label{fig:conformal_array}
\end{subfigure}\hfill
\begin{subfigure}{0.49\columnwidth}
    \centering
    \includegraphics[width=\linewidth]{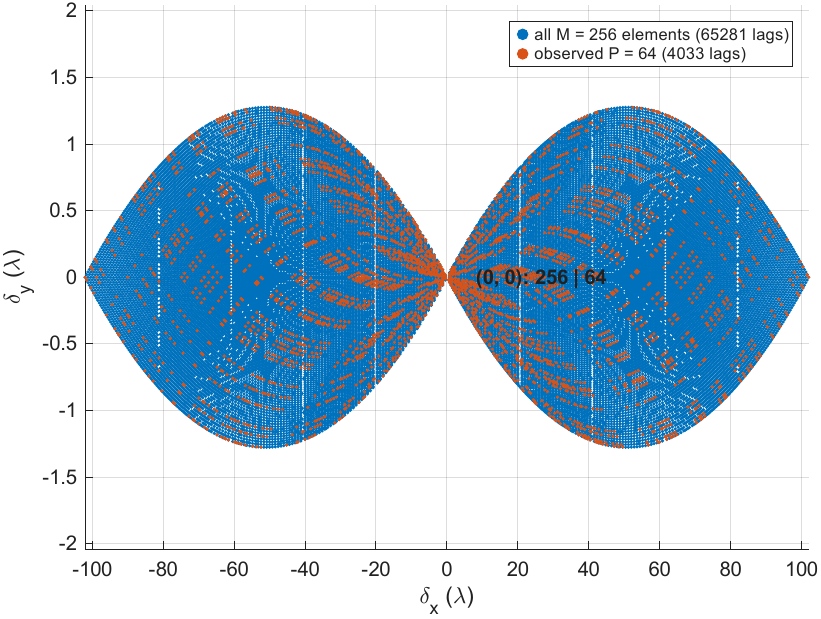}
    \caption{\small\sl Lag-space}
    \label{fig:conformal_lagspace}
\end{subfigure}
\caption{\small\sl Conformal array with $M=256$, $P=64$, $0.4\lambda$ spacing, and radius $10D$. The kernel has $\text{DoF} \approx 1500$. (a) Element positions and (b) lag-space. The vertical axes are scaled independently of the horizontal ones to accentuate the curvature.}
\label{fig:conformal_geometry}
\end{figure}

\begin{figure}[t]
\centering
\begin{subfigure}{0.49\columnwidth}
    \centering
    \includegraphics[width=\linewidth]{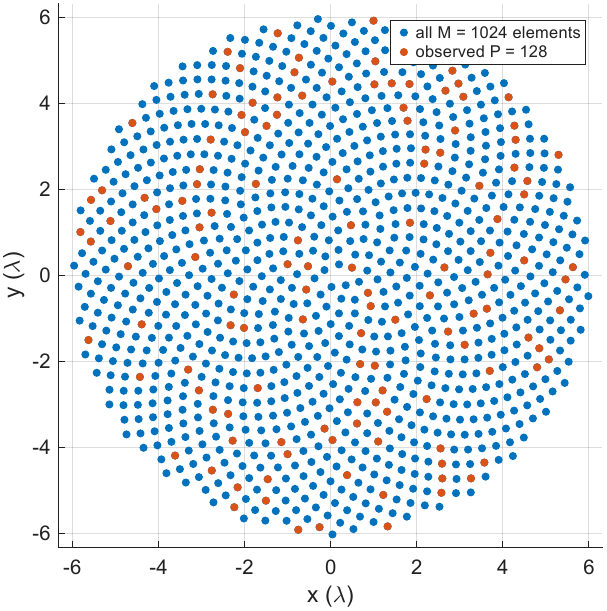}
    \caption{\small\sl Array geometry}
    \label{fig:sunflower_array}
\end{subfigure}\hfill
\begin{subfigure}{0.49\columnwidth}
    \centering
    \includegraphics[width=\linewidth]{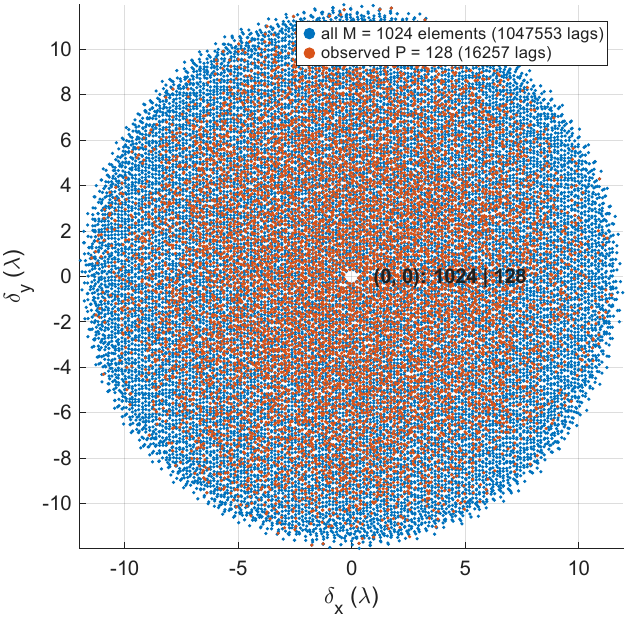}
    \caption{\small\sl Lag-space}
    \label{fig:sunflower_lagspace}
\end{subfigure}
\caption{\small\sl Sunflower array with $M=1024$, $P = 128$, and minimum spacing $0.3\lambda$. The kernel has $\text{DoF} \approx 1400$. (a) Element positions and (b) lag-space with the zero lag independently labeled.}
\label{fig:sunflower_geometry}
\end{figure}

In practice, observing a subset $\mathcal P$ of only $P=O(\sqrt{M})$ elements over $N$ snapshots suffices for the full $M \times M$ covariance matrix, since its $O(P^2) = O(M)$ lags match the DoF. The observed elements give the SCM
\begin{equation}\label{eq:scm_P}
    \bS_{\mathcal P} = \frac{1}{N}\sum_{t=1}^{N} \by_{\mathcal P}(t)\,\by_{\mathcal P}(t)^H,
\end{equation}
where $\by_{\mathcal P}(t)$ holds the entries of $\by(t)$ indexed by $\mathcal P$. The lags formed by $\mathcal P$, $\{\br_\ell - \br_m : \ell, m \in \mathcal P\}$, make up its lag-space, with each entry of $\bS_{\mathcal P}$ a noisy measurement of $\rho(\bdelta)$. Figs.~\ref{fig:conformal_geometry} and~\ref{fig:sunflower_geometry} show examples of this for a conformal array and a sunflower array~\cite{vigano2009}. The conformal array is a ULA bent along a circular arc, which makes it two-dimensional, while the sunflower array is aperiodic, so almost all of its lags are unique. Naturally, the subset observes a fraction of the array elements and thus only a sparse sample of the lags. Our kernel model must fill in the rest. Since the FE fit uses only the positions of the observed elements, our method applies to any array shape and choice of $\mathcal P$.

Our goal is to estimate the weights $\hat{\bb}$ from the SCM of the observed elements (either $M$ or $P$) and, with~\eqref{eq:fe_R}, the covariance estimate $\hat{\bR} = \bR(\hat{\bb})$ of the full array. This provides two advantages: accuracy and efficiency. When all $M$ elements are observed, the kernel model pools the measurements of all pairs near each lag and enforces a non-negative spectrum, making $\hat\bR$ a more accurate estimate than the SCM. Observing only $P = O(\sqrt{M})$ elements suffices while reducing the number of sampled channels and lowering the computation and memory. This matters in post-processing applications such as MVDR (Sec.~\ref{sec:mvdr}), where the beamformer weights are computed from our estimate without forming an $M \times M$ matrix. Our experiments compare the FE fits from all $M$ elements and from $P$ elements to demonstrate both advantages.

\section{Method and Experiments}
\label{sec:method}
\subsection{Fit and Algorithm}
\label{sec:fit}
We fit the weights to the sample covariance of the observed elements by least squares with ridge regularization,
\begin{equation}
\label{eq:ls}
    \min_{\bb \ge \bzero}\ \big\|\bS_{\mathcal P} - \bE_{\mathcal P}\,\diag(\bb)\,\bE_{\mathcal P}^H\big\|_F^2 + \mu\|\bb\|_2^2,
\end{equation}
where $\bE_{\mathcal P}$ holds the rows of $\bE$ for the observed elements, $\mathcal P$ (with $P \leq M$ elements), with columns $\be_{k,\mathcal P}$. Expanding the Frobenius norm and dropping the constant $\|\bS_{\mathcal P}\|_F^2$,~\eqref{eq:ls} becomes the non-negative quadratic program
\begin{equation}\label{eq:qp}
    \min_{\bb \ge \bzero}\ \bb^T(\bG + \mu\bI)\,\bb - 2\bh^T\bb,
\end{equation}
which depends on the data through $\bh$ and the geometry of the array through $\bG$, given in~\eqref{eq:h} and~\eqref{eq:G}. Both are computed with fast transforms, removing the need to form the $n \times n$ Gram matrix. We implement \eqref{eq:qp} in our experiments in Sec.~\ref{sec:exp}.
 
The entries of the data term, $\bh$, are the Bartlett spectrum~\cite{vantrees2002} of the observed data on the grid,
\begin{equation}
\label{eq:h}
\begin{split}
    h_k = \be_{k,\mathcal P}^H\bS_{\mathcal P}\,\be_{k,\mathcal P} 
     &=\frac{1}{N}\sum_{t=1}^{N}\big|\be_{k,\mathcal P}^H\by_{\mathcal P}(t)\big|^2 \\
    &= \sum_{\ell,m\in\mathcal P}[\bS_{\mathcal P}]_{\ell m}\,e^{-j\bomega_k^T(\br_\ell - \br_m)}.
\end{split}
\end{equation}
The last term is a sum over the $P^2$ lags generated from the pairs of differences in locations of the sensors in $\mathcal{P}$.  It can be evaluated at all $n$ grid frequencies at once with a single type-1 NUFFT~\cite{barnett2019}.

With $\Phi$ denoting the power beampattern of the observed elements, computed once with a NUFFT, the Gram matrix has entries
\begin{equation}
\label{eq:G}
\begin{gathered}
    G_{kk'} = \big|\be_{k,\mathcal P}^H\be_{k',\mathcal P}\big|^2 = \Phi(\bomega_{k'} - \bomega_k), \\
    \Phi(\bomega) = \Big|\sum_{m\in\mathcal P} e^{j\bomega^T\br_m}\Big|^2,
\end{gathered}
\end{equation}
which depends only on the difference of the grid frequencies. Since the frequencies are on a uniform grid, $\bG$ is (multilevel) Toeplitz with diagonal entries $G_{kk}=\Phi(\bzero)=P^2$. This matrix never needs to be formed, as its action can be implemented with a zero-padded FFT. Note that the effective rank of $\bG$, formed from all $M$ elements and restricted to the visible region, matches the DoF of the kernel.
 
We set the ridge coefficient $\mu = P^2L_0/N$, where $L_0 = \lambda_{\max}(\bG/P^2)$ is computed from the array geometry, so the regularization decreases as more snapshots are observed. Since $\bG \succeq 0$, the condition number of the problem is then bounded by
\begin{equation}\label{eq:cond}
    \kappa(\bG + \mu\bI) \le \frac{L}{\mu} = N + 1, \quad 
    L = P^2L_0 + \mu,
\end{equation}
independent of the array and the grid.
 
We then solve~\eqref{eq:qp} with FISTA~\cite{beck2009} with adaptive restart~\cite{odonoghue2015}. FISTA handles the constraint $\bb \ge \bzero$ through its proximal step, which simply sets negative weights to zero, so every iterate gives a PSD estimate. The only cost per iteration is one application of $\bG$ (one FFT pair). By~\eqref{eq:cond}, the number of iterations grows as $O(\sqrt{N})$ and stop when the KKT conditions of~\eqref{eq:qp} hold to a relative tolerance of $10^{-7}$.

\subsection{Experimental Results}
\label{sec:exp}
We first evaluate our proposed framework on a uniform linear array (ULA) and a nonuniform linear array, both of size $M=256$ with (mean) spacing $0.4\lambda$ at $f_c = 20$~GHz. The scene consists of $K=175$ uncorrelated sources with random powers and directions uniform in $|u_x| \leq 0.6$ with $10$~dB SNR. We take the median of five trials (sweeping $N$ from $10$ to $12800$), each observing a random subset of $P = 4\sqrt{M}$ ($P = 64$) elements. For each array we compare our $P$-element FE fit against our $M$-element FE fit and the SCM (including Toeplitz averaging for the ULA, as a best-case baseline).

\begin{figure}[t]
\centering
\includegraphics[width=.9\linewidth]{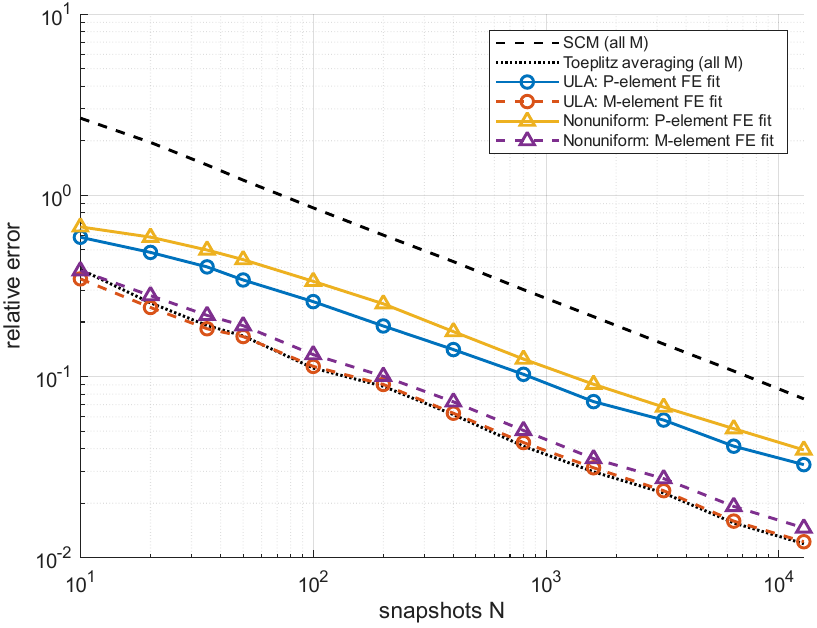}
\caption{\small\sl Relative Frobenius error of the full $M \times M$ covariance for the ULA and a nonuniform linear array with $M=256$, $P=64$, and (mean) spacing $0.4\lambda$, with the same sources, snapshots, and observed subsets. Both kernels have $\text{DoF} \approx 410$. The SCM of all $M$ elements has nearly the same error for both arrays. Toeplitz averaging applies only to the ULA and is a best-case baseline.}
\label{fig:nb_covariance}
\end{figure}
Fig.~\ref{fig:nb_covariance} shows that our method is robust to the geometry of the array. The two arrays have kernels with the same $\text{DoF} \approx 410$ but differ in their lag structure. On the ULA, every lag is measured many times, and the $M$-element FE fit matches Toeplitz averaging. Here, the $M$-element FE fit is the most accurate, followed by the $P$-element FE fit, and finally the SCM. On the nonuniform array, no two pairs share a lag, yet the FE fit applies without any change (apart from the grid calibration). With the same ordering and the same decay with $N$, the FE fit performs qualitatively the same on the nonuniform array as on the ULA. The method thus retains the accuracy of a structured estimator without requiring the structure.  

We now extend this to two-dimensional arrays, testing a sunflower array with $M=1024$ elements and a minimum spacing $0.3\lambda$ at $f_c = 20$~GHz. The scene consists of $K=300$ uncorrelated sources with random powers and directions uniform in $\Vert \bu \Vert \leq 0.6$ with $10$~dB SNR. We run the same experiment as above. Additionally, we compare our estimated kernel along $x$ at $N=800$ to the true kernel for further evidence. 

\begin{figure}[t]
\centering
\begin{subfigure}{0.49\columnwidth}
    \centering
    \includegraphics[width=\linewidth]{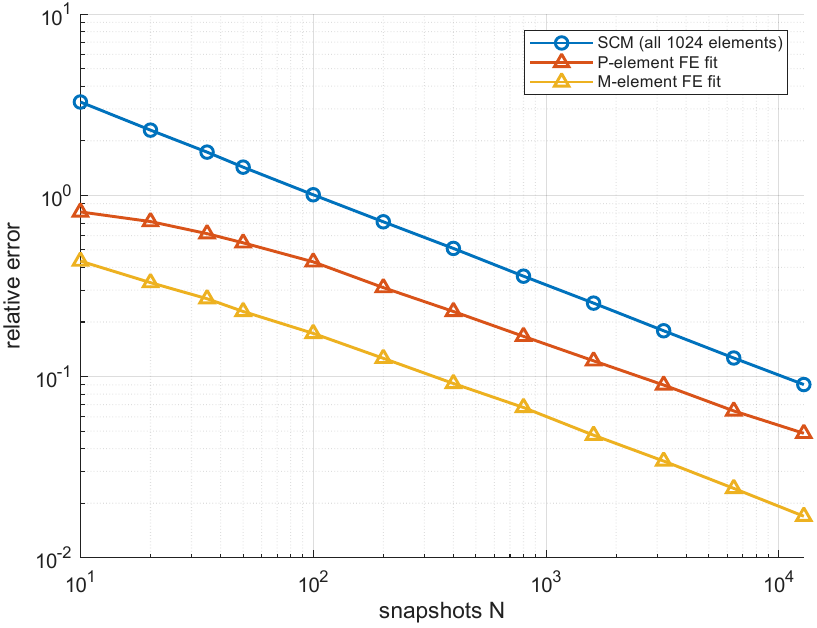}
    \caption{\small\sl Covariance error}
    \label{fig:sunflower_matrixerr}
\end{subfigure}\hfill
\begin{subfigure}{0.49\columnwidth}
    \centering
    \includegraphics[width=\linewidth]{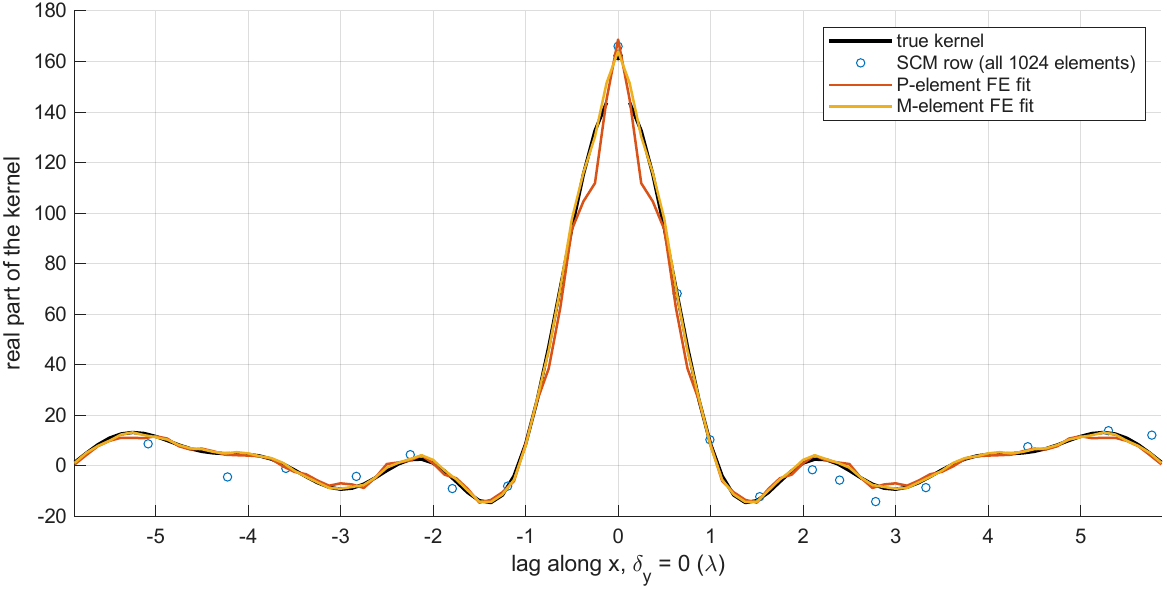}
    \caption{\small\sl Kernel at $N=800$}
    \label{fig:sunflower_kernelerr}
\end{subfigure}
\caption{\small\sl Sunflower array with $M=1024$, $P=128$, and minimum spacing $0.3\lambda$. (a) Relative Frobenius error of the full $M\times M$ covariance. The kernel has $\text{DoF} \approx 1400$. (b) Real part of the kernel along $x$ from the center element ($\delta_y=0$) at $N=800$, with the true kernel in black. The cut along $y$ behaves the same.} \label{fig:sunflower_results}
\end{figure}
The FE fit is applied exactly as before, with the grid extended in two dimensions. Both FE fits are more accurate than the SCM of all $M$ elements at every $N$. The $M$-element fit is the most accurate, and the $P$-element fit follows it while remaining well below the SCM. The kernel overlay at $N = 800$ shows where this accuracy comes from. The SCM row scatters around the true kernel, while the FE fits pool the measurements of nearby lags through the smooth kernel model. Even from far fewer lags, the $P$-element FE fit captures the main lobe and sidelobes of the kernel. This further supports our method's robustness to array geometry, as even on a non-redundant planar array it remains more accurate than the SCM of all $M$ elements while observing only $P = O(\sqrt{M})$ of them. Note that the conformal array, whose error curves are not shown, follows the same pattern.

\subsection{MVDR}
\label{sec:mvdr}
The estimated covariance is used directly in post-processing applications such as adaptive beamforming. For the MVDR beamformer~\cite{capon1969} with look direction $\bu_0$ and $\ba_0 = \ba(\bu_0)$, the weights for all $M$ elements are
\begin{equation}\label{eq:mvdr}
    \hat\bw = \frac{(\hat\bR + \epsilon\bI)^{-1}\ba_0}{\ba_0^H(\hat\bR + \epsilon\bI)^{-1}\ba_0}, \quad 
    \epsilon = 10^{-2}\,\frac{\tr(\hat\bR)}{M} = 10^{-2}\sum_{k=1}^{n}\hat\beta_k,
\end{equation}
with diagonal loading $\epsilon$~\cite{carlson1988}, the same for every estimator. For the FE fit, $\epsilon$ follows directly from the weights, since every diagonal entry of $\hat{\bR}$ equals $\sum_k \hat{\beta}_k$. We compute $\hat{\bw}$ with conjugate gradients (CG), which needs only products with $\hat{\bR}$ and can be expressed by~\eqref{eq:fe_R},
\begin{equation}
\label{eq:Rv}
    \hat{\bR}\bv = \bE(\hat{\bb} \odot \bE^H\bv),
\end{equation}
which costs one type-1 NUFFT and one type-2 NUFFT. Each CG iteration therefore costs $O(M\log M + n\log n)$ operations and $O(M + n)$ memory, and $\hat\bR$ is never formed. Since $\hat\bR$ is PSD by construction, $\hat\bR + \epsilon\bI$ is positive definite, so the MVDR weights are always well defined and can be computed directly by CG.

Using the sunflower array setup of Sec.~\ref{sec:exp}, we steer toward $u_{0,x} = 0.1$, slightly off broadside, and compare $\hat{\bw}$ with the ideal weights, $\bw_{\rm ideal}$, obtained from the true covariance $\bR$. We report the excess output power and the decoded-signal error. The excess output power, $\hat{\bw}^H\bR\hat{\bw}/(\bw_{\rm ideal}^H\bR\bw_{\rm ideal}) - 1$, is the signal-to-interference-plus-noise ratio (SINR) loss due to estimation minus one, so the value of $1$ corresponds to a $3$~dB loss. The decoded-signal error is the relative MSE of the decoded target on independent test snapshots, whose floor is the error of the ideal weights.

\begin{figure}[t]
\centering
\begin{subfigure}{0.49\columnwidth}
    \centering
    \includegraphics[width=\linewidth]{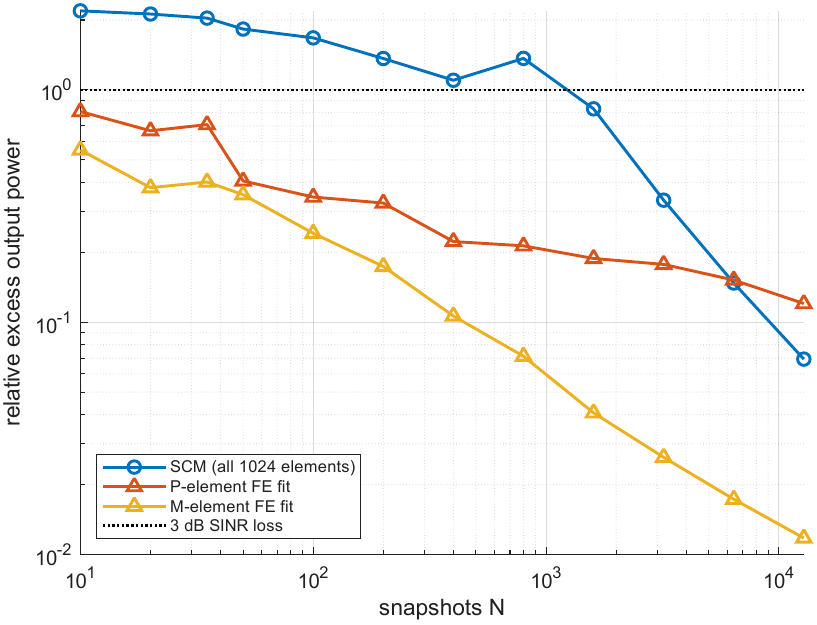}
    \caption{\small\sl Excess output power}
    \label{fig:sunflower_mvdr}
\end{subfigure}\hfill
\begin{subfigure}{0.49\columnwidth}
    \centering
    \includegraphics[width=\linewidth]{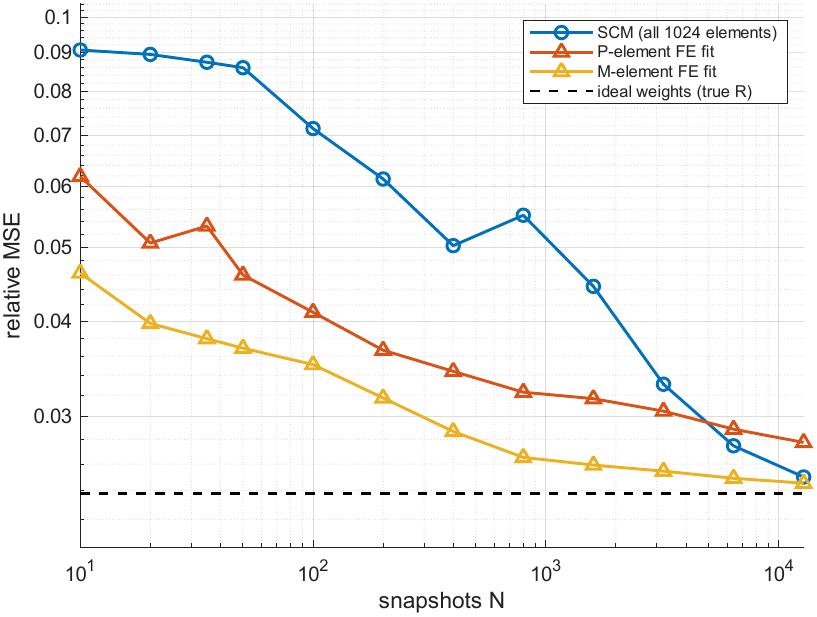}
    \caption{\small\sl Decoded-signal error}
    \label{fig:sunflower_mvdrsignal}
\end{subfigure}
\caption{\small\sl MVDR for the sunflower array with $M=1024$, $P=128$, minimum spacing $0.3\lambda$, and look direction $(u_{0,x},u_{0,y})=(0.1,0)$. (a) Excess interference plus noise over the ideal weights, with the $3$~dB SINR loss (dotted black). (b) Relative MSE of the decoded target on independent test snapshots, with the ideal weights as the floor (dashed black).}
\label{fig:sunflower_mvdr_results}
\end{figure}
In Fig.~\ref{fig:sunflower_mvdr_results} we observe that the $M$-element FE fit is always below the $3$~dB SINR loss and the $P$-element FE fit falls below it within a small number of snapshots, far fewer than the SCM requires. Only at $N \gg M$~\cite{reed1974} does the SCM overtake the $P$-element FE fit, whose accuracy is limited by the lags it observes. 

Post-processing therefore requires only the fitted weights $\hat{\bb}$, which define a PSD covariance that yields well-defined beamformer weights for all $M$ elements without forming any $M \times M$ matrix. The $M$-element fit gives more accurate weights than the SCM, while the $P$-element fit gives comparable weights at a lower computational cost.

\subsection{Computational Cost} 
\label{sec:cost}
Our proposed method only uses the snapshots when forming the SCM of the $P=\alpha\sqrt{M}$ observed elements, which costs $O(NP^2)=O(\alpha^2MN)$. All the other steps operate on the grid of $n = O(M)$ frequencies (calibrated once from the array geometry), with fast transforms. Each FISTA iteration is one FFT pair, $O(M\log M)$, and the solve takes $O(\sqrt N)$ iterations by~\eqref{eq:cond}, so our method costs $O(MN + \sqrt{N}\,M \log M)$ operations and $O(M)$ memory per data set. In contrast, the SCM of all $M$ elements needs $O(M^2N)$ operations and $O(M^2)$ memory. Moreover, the FE fit performs well with $N \ll M$ snapshots.

For MVDR, each look direction adds one CG solve of $O(\mathrm{iter}_{\rm CG}\, M\log M)$, whereas the SCM requires an $O(M^3)$ factorization per data set and $O(M^2)$ per look direction. Table~\ref{t:costs} compiles these costs.
\begin{table}[t]
\centering
\small
\setlength{\tabcolsep}{4pt}
\begin{tabular}{@{}lll@{}}
\toprule
Stage & Cost & How often \\
\midrule
\multicolumn{3}{@{}l}{\textbf{Proposed} ($P = \alpha\sqrt M$ elements)} \\
Grid calibration & $\mathrm{iter}_{\rm cal} \times O(M\log M)$ & once per array \\
$\Phi$, $L_0$ & $O(M\log M)$ & once per subset \\
SCM of $\mathcal P$ & $8\alpha^2MN$ & per data set \\ 
Data term $\bh$ & $O(M\log M)$ & per data set \\
FISTA solve & $O(\sqrt N\, M\log M)$ & per data set \\
MVDR (CG solve) & $O(\mathrm{iter}_{\rm CG}\, M\log M)$ & per look direction \\
Memory & $O(M)$ & \multicolumn{1}{c}{--} \\
\midrule
\multicolumn{3}{@{}l}{\textbf{SCM} ($M$ elements)} \\
SCM & $8M^2N$ & per data set \\
MVDR factorization & $O(M^3)$ & per data set \\
MVDR solve & $O(M^2)$ & per look direction \\
Memory & $O(M^2)$ & \multicolumn{1}{c}{--} \\
\bottomrule
\end{tabular}
\caption{\small\sl Cost per stage with $P = \alpha\sqrt M$ observed elements and a grid of $O(M)$ sinusoids. $\mathrm{iter}_{\rm cal}$ is the number of iterations for the grid calibration and $\mathrm{iter}_{\rm CG}$ is the number of CG iterations. In broadband, $M$ becomes $MN_t$ to account for the added time dimension.}
\label{t:costs}
\end{table}

\begin{figure}[t]
\centering
\begin{subfigure}{0.49\columnwidth}
    \centering
    \includegraphics[width=\linewidth]{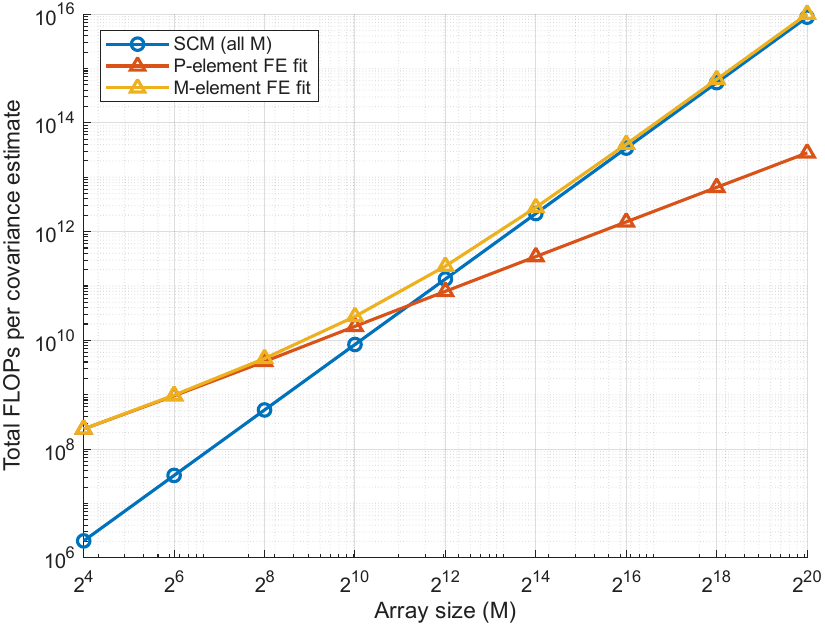}
    \caption{\small\sl FLOPs per estimate}
    \label{fig:sunflower_cost}
\end{subfigure}\hfill
\begin{subfigure}{0.49\columnwidth}
    \centering
    \includegraphics[width=\linewidth]{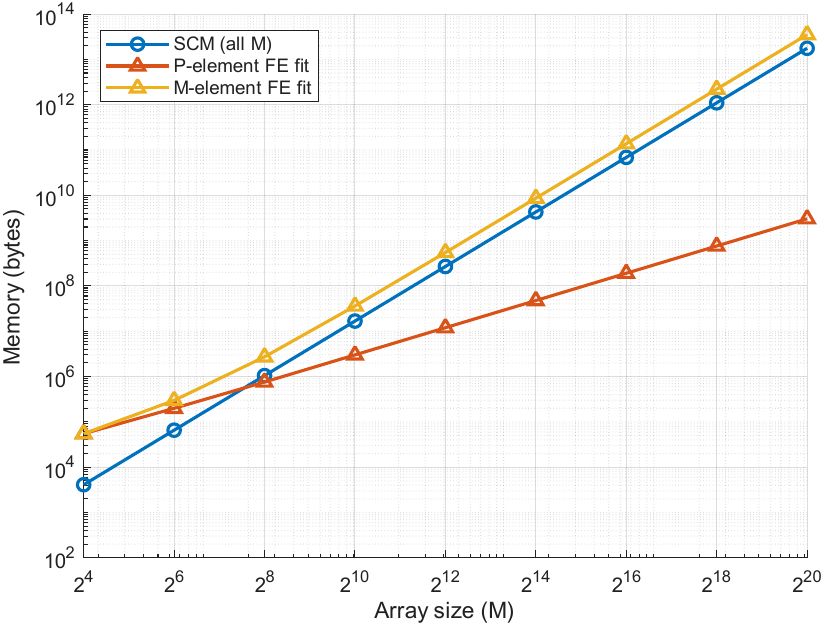}
    \caption{\small\sl Memory}
    \label{fig:sunflower_mem}
\end{subfigure}
\caption{\small\sl Cost against array size, $M$, for the sunflower array. (a) Total FLOPs per covariance estimate with $N=1000$ snapshots and $600$ FISTA iterations, setup excluded. (b) Memory in bytes.}
\label{fig:sunflower_costs}
\end{figure}
Fig.~\ref{fig:sunflower_costs} shows this for the sunflower array relative to $M$ with $N=1000$ and a fixed $600$ FISTA iterations. The $M$-element FE fit, which forms the SCM of all $M$ elements, has a cost that follows that of the SCM, but as Sec.~\ref{sec:exp} showed, it is more accurate. The $P$-element FE fit adds efficiency, its FLOPs and memory growing nearly linearly in $M$ rather than as $M^2$, showing the increased benefit for massive arrays.

\subsection{Broadband Extension}
\label{sec:bb}
Large arrays often operate over wide bands, where the delay across the aperture spans several samples and the narrowband model no longer holds. We extend our method to the broadband case to show that it is not limited to narrowband applications. 

For a broadband signal, the spatial frequency (with wavenumber $k_0 + \nu/c$) of each source changes across the band, so the kernel gains a temporal dimension and becomes the space--time kernel,
\begin{equation}\label{eq:bb_kernel}
    \rho(\bdelta,\tau) = \sum_{k=1}^{K}\int p_k(\nu)\, e^{j\left((k_0 + \nu/c)\,\bu_k^T\bdelta + \nu\tau\right)}\,\frac{d\nu}{2\pi},
\end{equation}
where $\tau$ is the time lag, $p_k(\nu)$ is the power spectral density of source $k$, and $\nu$ is the temporal frequency where $|\nu| \le 2\pi W$ over the band $f_c \pm W$. A snapshot is a block of $N_t$ samples taken with sampling period $T_s$ on every element, so the covariance is $MN_t \times MN_t$. The grid gains a temporal axis, but the model kernel and covariance remain analogous to the narrowband form,
\begin{equation}\label{eq:bb_model}
\begin{gathered}
    \rho_{\bb}(\bdelta,\tau) = \sum_{k=1}^{n} \beta_k\, e^{j(\bomega_k^T\bdelta + \nu_k\tau)}, \\
    \bR(\bb) = \bE\diag(\bb)\bE^H, \quad 
    \be_k = \be_{\rm t}(\nu_k) \otimes \be_{\rm sp}(\bomega_k),
\end{gathered}
\end{equation}
where $[\be_{\rm t}(\nu)]_i = e^{j\nu iT_s}$, $i = 0,\dots,N_t-1$, and $[\be_{\rm sp}(\bomega)]_m = e^{j\bomega^T\br_m}$ as in~\eqref{eq:fe_R} are the respective time and space components of the steering vector. The data term, $\bh$, is computed from the time-lag blocks, which are $M \times M$ blocks summed over all pairs at the same lag $\tau$, of the space--time SCM. The Gram matrix,
\begin{equation}
\label{eq:bbGram}
G_{kk'} = \Phi_{\rm t}(\nu_{k'} - \nu_k)\,\Phi(\bomega_{k'} - \bomega_{k}),
\end{equation}
is separable with $\Phi_{\rm t}(\nu) = |\sum_{i}e^{j\nu i T_s}|^2$  and $\Phi(\bomega)$ as in~\eqref{eq:G} so that $\bG\bb$ is still one FFT pair with an added time dimension. The ridge coefficient becomes $\mu=(PN_t)^2L_0 / N$. The same FISTA solver and CG MVDR apply unchanged from the narrowband form.

We test the broadband extension on the same sunflower array, sources, and observed subsets as in Sec.~\ref{sec:exp}, with each source spread over the band with $W = 2$~GHz and blocks of $N_t = 8$ samples at interval $T_s = 0.2$~ns ($25\%$ above the complex Nyquist rate). We report the median across three trials sweeping $N$ from $10$ to $2000$ blocks.

\begin{figure}[t]
\centering
    \includegraphics[width=.9\linewidth]{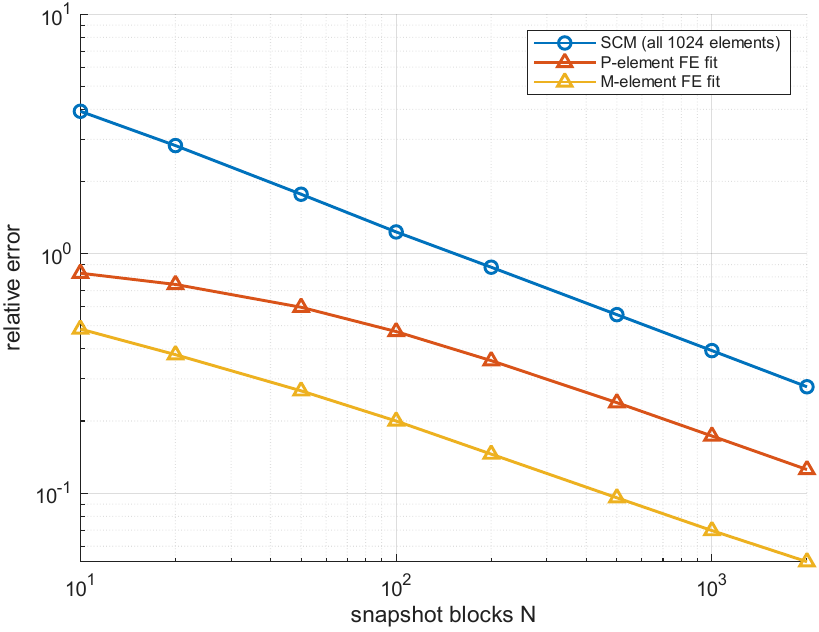}
\caption{\small\sl Relative Frobenius error of the full $MN_t \times MN_t$ space--time covariance  for the broadband sunflower array with $M=1024$, $P=128$, and minimum spacing $0.3\lambda$. The kernel has $\text{DoF} \approx 14 \times 1400$, the product of the temporal and spatial DoFs.}
\label{fig:bb_sunflower_results}
\end{figure}
Fig.~\ref{fig:bb_sunflower_results} shows the same pattern and ordering as the narrowband experiment (Fig.~\ref{fig:sunflower_results}). The $M$-element FE fit is the most accurate, followed by the $P$-element FE fit, and lastly the space--time SCM. Our FE fit has $O(MN_t)$ weights, well-determined from far fewer blocks than the space--time SCM requires. The broadband problem is substantially harder, as the covariance grows to $MN_t \times MN_t$, yet the extension required no change to the framework beyond adding a time axis to the grid.

\section{Conclusion}
\label{sec:conclusion}
We presented a covariance estimation framework for massive arrays that represents the covariance kernel on a fixed frequency grid with non-negative weights, giving a matrix-free PSD estimate for any array geometry. The framework offers two advantages: accuracy and efficiency. The fit from all $M$ elements is more accurate than the SCM on every geometry tested, and when observing only $P = O(\sqrt{M})$ elements, the fit is efficient, costing only $O(MN + \sqrt N\, M \log M)$ operations and $O(M)$ memory per data set. The framework also extends naturally to broadband arrays and to post-processing tasks.

The framework assumes stationarity, far-field sources, and white noise. Future work will address mutual coupling, near-field sources, and scenes that vary across the aperture, as well as how to choose the observed subset.

\bibliographystyle{IEEEtran}
\bibliography{refs}
 
\end{document}